\documentclass[%
 reprint,
superscriptaddress,
prl,
nofootinbib,
 amsmath,amssymb,
 aps,
]{revtex4-2}
\usepackage{xcolor}
\usepackage{graphicx}
\usepackage{dcolumn}
\usepackage{bm}

\usepackage[utf8]{inputenc}
\usepackage{amsmath,amssymb}
\usepackage{graphicx}
\usepackage[colorlinks=true,linkcolor=blue,citecolor=blue,urlcolor=blue]{hyperref}

\newcommand{\Gs}{\Gamma^{*}}
\newcommand{\kB}{k_{\rm B}}
\newcommand{\wdlw}{\omega_{p,\rm DLW}}
\newcommand{\Docp}{D_{\rm OCP}}
\newcommand{\Dse}{D_{\rm SE}}
\newcommand{\Dp}{D_{\rm P}}

\begin{document}

\title[Tracer diffusion in strongly coupled Yukawa plasmas]{Tracer Diffusion in Strongly Coupled Plasmas}

\author{Matt E. Caplan}
\email{mecapl1@ilstu.edu}
\author{Nevin T. Smith}
\affiliation{Department of Physics, Illinois State University, Normal, IL 61790, USA}

\date{\today}

\begin{abstract}
Diffusion coefficients of trace ions in dense plasmas are used for modeling transport in astrophysics and fusion, but no general theory exists at strong coupling. We argue that a practical solution follows from simple theory where an ion of charge $Z$ is effectively a sphere of radius $Z^{1/3}$. High charge impurities therefore diffuse as Stokes--Einstein spheres in a viscous host while low charge impurities instead percolate through a heavier host. We derive a simple analytic law and show that it agrees with molecular dynamics simulations to about 10\% for charge ratios as large as 32. For the lightest ions, the percolation branch even continues to work when the host crystallizes.
\end{abstract}


\maketitle

\section{Introduction}

Transport in the one component plasma (OCP), ions of one species in a neutralizing background interacting via a Coulomb force, has been studied for half a century for its importance for astrophysics and fusion. At weak coupling the ions scatter in distant binary collisions and Chapman-Enskog theory is effectively exact \cite{ChapmanCowling,Paquette1986}, while at strong coupling ($\Gamma\gtrsim$1) up to crystallization, nearest neighbor Coulomb energies are greater than kinetic thermal energies and so ions become trapped in place by their neighbors in a liquid-like phase. This is less amenable to an exact theory because of the many body nature of the collisions and the resulting `caging.' Nevertheless, molecular dynamics and collision integrals with effective potentials are useful for obtaining transport coefficients to high accuracy across the whole fluid phase, both for the Coulomb interaction and for the screened (Yukawa) interaction \cite{Hansen1975,Ohta2000,Daligault2006,Daligault2012PRL,Daligault2012PRE,Baalrud2013,Stanton2016,Saigo2002,Donko2008,Daligault2014,Caplan2022,Caplan2023,CaplanLetter}.

The general problem of transport in mixtures is far more difficult and there is no general theory at strong coupling. Even the simplest mixture, a binary, adds a charge ratio, a mass ratio, and a concentration to the coupling and screening parameters of the OCP, so MD can only efficiently sample a small part of that space. Self diffusion and interdiffusion in binary ionic mixtures have been simulated and modeled extensively \cite{Hansen1985,Daligault2012PRL,Haxhimali2014,Ticknor2016,Shaffer2017,Hughto2010,Caplan2022,CaplanLetter}, but no general closed form for the strongly coupled regime has emerged. Ultimately, the coefficient that hydrodynamic and stellar models need is an interdiffusion coefficient which sets the flux of one species relative to the other. However, interdiffusion is a collective property of the whole mixture. Unlike self diffusion, it cannot be averaged over the particles of a species and thus converging it with MD requires very long trajectories \cite{Daligault2012PRL,White2019}. In practice it is often easier to estimate it from the self diffusion coefficients of the species through the Darken relation; this is probably accurate to 10-20\% in mixtures of light elements but could be as bad as a factor of two in highly asymmetric ones \cite{White2019}. 

In this work we consider the simplest limit of this problem, a single ion of one species (a tracer) in a host of another. When one species is dilute the interdiffusion coefficient reduces to the self diffusion coefficient of that species, so tracer diffusion is a useful and well defined limit of the general problem and one that MD can resolve to high precision, and it is also the case that many applications need. For example, light ions in a heavy host occur where trace H or He burns in dense stellar matter while heavy ions in a light host control the sedimentary cooling delays in white dwarfs \cite{Bildsten2001,Bauer2020,Caplan2021,Blouin2021}, and the mixing of high $Z$ dopants into the fuel in inertial confinement fusion (ICF) \cite{Stanton2016,Haxhimali2014,Ticknor2016}.

There has been considerable progress on this problem. Practical fits now bridge kinetic theory at weak coupling and caged dynamics at strong coupling for both the OCP and ionic mixtures \cite{Daligault2012PRE,Daligault2012PRL,Caplan2022,Caplan2023}, while MD of asymmetric mixtures has tested such models for heavy impurities in light plasmas \cite{Haxhimali2014}. Bildsten \& Hall \cite{Bildsten2001} proposed that heavy ions settling in white dwarfs diffuse as Stokes--Einstein spheres, and this picture has since been tested with MD \cite{Daligault2006,Hughto2010} and extended to mixtures \cite{Bauer2020}, leading to the charge scaling $D\propto Z^{-0.6}$ of Caplan, Bauer \& Freeman \cite{Caplan2022} that is now used in stellar evolution codes \cite{Jermyn2023}. However, these models generally struggle at large charge ratios and in mixtures near crystallization. For example, the scaling of Ref.~\cite{Caplan2022} was fit at charge ratios close to one and has errors of 30--40\% for $^{56}$Fe in a carbon--oxygen plasma, a charge ratio of about four \cite{Caplan2023}.

Getting the light and the heavy limits both right in the same law is challenging because different physics governs each. Nevertheless, two limits are simple. An ion with a charge much larger than its host repels many host ions to large distances and so it moves among them like a large sphere in a viscous fluid, and thus should obey the Stokes--Einstein relation as above. Meanwhile, an ion with a charge much smaller than its host is only weakly coupled to it, even when the host is about to freeze. It should therefore move like a particle of a nearly ideal gas through the gaps between the host ions, and its transport is then a problem of percolation through a crowded medium \cite{Kirkpatrick1973,Stauffer1994}.

For these reasons we are motivated to develop here a simple, physically motivated law for tracer diffusion. Our law smoothly connects small to large charge ratios which we fit to new MD of tracers with charge ratios up to 32 in Yukawa plasmas at temperatures spanning the onset of caging to freezing. To our knowledge this range of charge ratios has not been mapped systematically before. We begin in Sec.~\ref{sec:theory} by presenting fits for the diffusion coefficient and viscosity of the host, and then build the two branches of the tracer law. In Sec.~\ref{sec:md} we present our MD, compare it to the law, and show that our percolation theory also holds for light ions moving in a crystal. We conclude in Sec.~\ref{sec:discussion}.

\section{Theory}\label{sec:theory}

We consider a host of ions with charge $Z_1e$, mass $m_1$, and number density $n$ interacting through the two-body Yukawa potential $ e^2Z_1^2\, \mathrm{e}^{-r/\lambda}/r$. With ion sphere radius $a=(3/4\pi n)^{1/3}$ and plasma frequency $\omega_p=(4\pi nZ_1^2e^2/m_1)^{1/2}$, the OCP is fully characterized by its coupling and screening parameters
\begin{equation}
\Gamma=\frac{Z_1^2e^2}{a\,\kB T},\qquad \kappa=\frac{a}{\lambda}.
\end{equation}
The tracer has charge $Z_2e$ and mass $m_2$, and we call $\rho=Z_2/Z_1$ its charge ratio.

Screening softens the cages of the ions and lengthens the oscillation period by a factor of the dust lattice wave correction \cite{Vaulina2000,Vaulina2002,Melandso1996}
\begin{equation}
f(\kappa)=\mathrm{e}^{-\tilde\kappa}\left(1+\tilde\kappa+\tfrac12\tilde\kappa^2\right),\qquad \tilde\kappa=\left(\tfrac{4\pi}{3}\right)^{1/3}\kappa,
\label{eq:f}
\end{equation}
and the Yukawa OCP freezes where $\Gamma f=\Gamma_{\rm crit}$, with $\Gamma_{\rm crit}=175.7$ the melting point of the Coulomb OCP \cite{Baiko2022}. We therefore use a homologous coupling,
\begin{equation}
\Gs=\frac{\Gamma f(\kappa)}{\Gamma_{\rm crit}},\qquad \wdlw=f^{1/2}\,\omega_p ,
\label{eq:gs}
\end{equation}
so that the liquid occupies $\Gs<1$ and $\wdlw$ is the frequency at which an ion oscillates in its cage. The natural length and time scale is thus $a$ and $\wdlw$, so diffusion coefficients throughout are in units of $a^2\wdlw$ and viscosities in units of $m_1na^2\wdlw$. 
Eq.~\eqref{eq:gs} follows the melt line of Hamaguchi \cite{Hamaguchi1997} to a few percent for $\kappa\lesssim1$ but only to about 7\% at $\kappa=2$ and 3, so fitting there would bias the parameters away from the regime where the scaling works best.
Fortunately, the most relevant $\kappa$ for white dwarfs and neutron stars is $0.3\lesssim\kappa\lesssim0.7$ while ICF plasmas may reach $\kappa\approx1.5$, so we can fit our models to $\kappa<2$. Any MD data below for $\kappa=2$ and 3 is thus reported only as test of our law but is given no weight in the fits.

We start with the diffusion coefficient and viscosity of the host. Our OCP diffusion coefficient is adapted from Caplan, Bauer, \& Freeman \cite{Caplan2022},
\begin{equation}
\Docp=\frac{P(\kappa)\,S(\kappa,\Gamma)}{f^{1/2}\,\Gamma^{5/2}\ln(1+\Lambda)}\,\mathrm{e}^{-B\,\Gs},
\label{eq:docp}
\end{equation}
where $B=1.48$ and
\begin{equation}
\begin{aligned}
\Lambda&=C(\kappa)/\big(\sqrt3\,\Gamma^{3/2}\big),\\
C(\kappa)&=2.12+1.5\,{\rm erf}\big(0.35\,\kappa^2\big),\\
P(\kappa)&=1.59\left(1+\tfrac12\kappa^{5/3}\right),\\
S(\kappa,\Gamma)&=1+\alpha\,\mathrm{e}^{-(\Gamma^*_{\rm on}/\Gs)^{3/2}},
\end{aligned}
\label{eq:pc}
\end{equation}
with $\alpha=0.21$, $\Gamma^*_{\rm on}=0.052$. Here $\Lambda$ is the argument of the Coulomb logarithm extended to strong coupling \cite{Daligault2012PRE}, so that without $S$ and the exponential Eq.~\eqref{eq:docp} is the Chapman--Spitzer result. The exponential is an Eyring factor for thermally activated hops between cages \cite{Eyring1936,Daligault2012PRE,Daligault2012PRL}, and $S$ is an empirical correction to delay the Eyring turn on. The parameters were fit to the OCP MD of Ref.~\cite{Daligault2012PRE} and matches our host diffusion coefficients to about 5\%; our measured $D_1$ is a bit higher from finite size and long time corrections that we apply to our MD in Sec.~\ref{sec:md}.

\begin{figure}[t]
\includegraphics[width=\columnwidth]{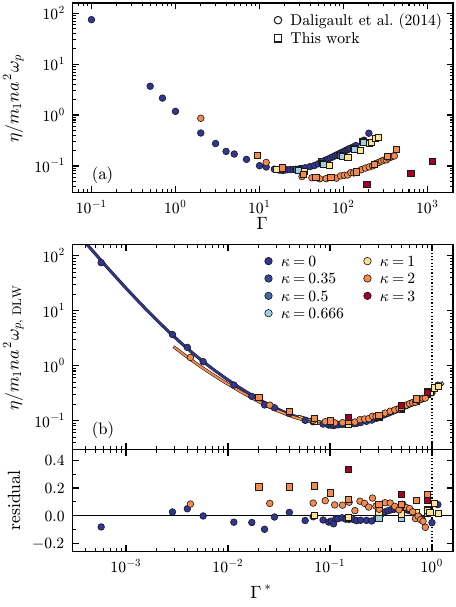}
\caption{Shear viscosity of the Yukawa OCP from our MD (squares) and from Daligault \textit{et al.}~\cite{Daligault2014} (circles). (a) Viscosity in units of $\omega_p$ against $\Gamma$. (b) The viscosity is universal when rescaled using the screening correction where $\omega_p$ is replaced by $\wdlw$ and $\Gamma$ by $\Gs$. Our fit from Eq.~\eqref{eq:eta} (lines) is good to about 5\% for $\kappa\leq1$. The dotted line marks melting at $\Gs=1$ so points beyond it are supercooled liquid.\label{fig:visc}}
\end{figure}

In Fig.~\ref{fig:visc} we show the shear viscosity $\eta$ of the host, which we measured in every simulation of Sec.~\ref{sec:md}, along with the MD of Daligault \textit{et al.}~\cite{Daligault2014} for $\kappa=0$ and 2. When plotted against $\Gamma$ in units of $\omega_p$ the curves for different $\kappa$ are well separated (Fig.~\ref{fig:visc}a), but against $\Gs$ in units of $\wdlw$ they collapse onto a single curve for $\kappa\le1$ (Fig.~\ref{fig:visc}b). The viscosity has a minimum near $\Gs\approx0.1$. Below the minimum momentum is carried by moving ions and $\eta$ is proportional to the diffusion coefficient, while above it momentum is handed from cage to cage so $\eta$ grows as the cages stiffen. We write two limiting laws $x$ and $y$ and smoothly transition between them with $(x^p+y^p)^{1/p}$, which returns the larger of the two far from their intersection, with $p$ setting the sharpness of the transition. We therefore propose
\begin{equation}
\eta=\left[\left(r\,\Docp\right)^{3/2}+\left(\eta_0\,\Gamma^{*\,1/3}\mathrm{e}^{\Gs}\right)^{3/2}\right]^{2/3},
\label{eq:eta}
\end{equation}
with $r=0.6$, $\eta_0=0.125$, and $p=3/2$. The second term, for the caged liquid, depends on $\Gs$ alone.

The fit in Fig.~\ref{fig:visc}b is good to about 5\% for $\kappa\le1$ spanning the weakly coupled gas to the supercooled liquid. There is likely some next order dependence on $\kappa$, especially at $\kappa\gtrsim2$, that is not well handled by the DLW correction at stronger screening, but this is unsurprising and well known \cite{Vaulina2000}. The new MD in this work is generally in agreement with Daligault to within MD noise; only at $\kappa\geq2$ and $\Gs<0.6$ does the fit start to diverge from our MD and that of Ref.~\cite{Daligault2014}, with the largest differences right near melting.   

From the viscosity we can build the Stokes--Einstein branch of the theory for high $Z$ impurities in a low $Z$ host. A sphere of radius $R_2$ in a fluid of viscosity $\eta$ experiences Brownian motion with a diffusion coefficient given by the Stokes--Einstein relation, $D_2 =\kB T/(4\pi\eta R_2)$, which in our units is
\begin{equation}
\Dse=\frac{1}{9\,\Gamma f\,\eta\,R_2}.
\label{eq:se}
\end{equation}
\noindent The simplest choice for the radius is that of the tracer's ion sphere, $R_2 \propto Z_2^{1/3}$ or equivalently $\rho^{1/3}$. This is the radius of the hole that a charge $Z_2$ opens in a cold Coulomb host, where the host charge missing from the hole equals the charge of the tracer. In a Yukawa host the same argument gives a smaller hole, because the interaction is short ranged and less host charge has to be removed. For a uniform host the radius $R$ of the hole obeys
\begin{equation}
\kappa R\cosh\kappa R-\sinh\kappa R=\tfrac13\rho\,\kappa^3 ,
\label{eq:hole}
\end{equation}
which is approximately solved to 1\% for $\kappa\le2$ and $\rho\le32$ by $R=\rho^{1/3}\big(1+\tfrac{2}{15}\kappa^2\rho^{2/3}\big)^{-1/4}$. Radii are thus measured relative to that of a host ion, taken to be one.

Near melting our MD data motivates an additional correction. We observe that heavy ions diffuse more slowly than this radius would predict by an amount that grows with $\rho$ and with $\Gs$. An exponent of $\rho$ that grows linearly with the coupling describes this well, so we propose
\begin{equation}
R_2=\rho^{\,1/3+c\,\Gs}\left[\frac{1+\tfrac{2}{15}\kappa^2}{1+\tfrac{2}{15}\kappa^2\rho^{2/3}}\right]^{1/4},
\label{eq:radius}
\end{equation}
with one fit parameter, $c$. Since the viscosity of the caged liquid is proportional to $\mathrm{e}^{\Gs}$, the $c\Gamma^*$ term is equivalent to raising the barrier for thermally activated motion by a factor $1+c\ln\rho$ relative to the host. Qualitatively, a larger ion must displace more of its neighbors to move so fewer of its attempts have enough energy to succeed, but this term is ultimately empirical. However, the screening factor in brackets has no free parameter.

We now consider the percolation branch of the theory for low $Z$ impurities diffusing among a high $Z$ host.
The coupling of a tracer to a host ion is $\Gamma_{12}=e^2 Z_1 Z_2 / a k_B T=\rho\,\Gamma$. For $\rho\ll1$ this can be small even when the host is close to freezing, so a light tracer is not trapped and travels between the host ions with little hindrance. Its diffusion coefficient is that of a free particle, reduced by the fraction of paths that are wide enough for it to pass,
\begin{equation}
\Dp=\frac13\,v\,\ell\left(1-\frac{R_2}{R_{\rm c}}\right)^{2}
=\frac{\kB T}{\mu\,\nu}\left(1-\frac{\rho^{1/3}}{a_{\rm c}}\right)^{2}
\label{eq:dp}
\end{equation}
for $\rho^{1/3}<a_{\rm c}$, and $\Dp=0$ otherwise. Here $v=(3\kB T/\mu)^{1/2}$ is the thermal speed, $\ell=v/\nu$ is the mean free path, $\mu=m_1m_2/(m_1+m_2)$ is the reduced mass, and $\nu$ is a collision frequency. For this branch we take the radius of the tracer to be that of its ion sphere, $R_2=\rho^{1/3}$, without the corrections of Eq.~\eqref{eq:radius}, and $R_{\rm c}=a_{\rm c}$ is the largest radius that can pass, both in units of $a$.

The parenthetical factor is a percolation threshold. A tracer can only pass through gaps between host ions that are wider than its own ion sphere, so larger tracers find fewer open paths and beyond a critical radius $a_{\rm c}$ no connected path remains. In percolation theory, the conductivity of a random network with a fraction $q$ of its links open falls to zero at a critical fraction $q_{\rm c}$ as $(q-q_{\rm c})^t$ with $t\approx2$ in three dimensions \cite{Kirkpatrick1973,Stauffer1994}. By analogy we take the power to be quadratic and only fit $a_{\rm c}$.

For the collision frequency we propose
\begin{equation}
\nu=\nu_0\,\omega_{12}\,\frac{\rho\,\Gamma^{*\,1/3}}{1+\Gamma_0/(\rho\,\Gamma)},\quad
\omega_{12}^2=\frac{4\pi nZ_1^2e^2}{\mu},
\label{eq:nu}
\end{equation}
where $\omega_{12}$ is the plasma frequency of the host with $m_1$ replaced by the reduced mass. We use the pair plasma frequency rather than $\wdlw$ because a light tracer scatters from individual host ions. The factor $\Gamma^{*\,1/3}$ is empirical. The dependence on $\rho$ and $\rho\Gamma$ follows from the dimensionless impact parameter for large angle scattering, ${b/a\approx Z_1Z_2e^2/\kB T=\rho\,\Gamma}$. For $b\ll a$ the tracer scatters from one host ion at a time with a cross section $\sim b^2$, so $\nu\propto\rho^2$. For $b/a\gtrsim 1$ it interacts with several host ions at once, and we find that $\nu$ grows only as $\rho$. This is again a smooth transition with an intersection near $b/a=\Gamma_0$. 

We now construct our tracer diffusion law with a simple sum of the two channels for diffusion,
\begin{equation}
D_2=\Dse+\Dp .
\label{eq:law}
\end{equation}
Observe that $D_{\rm SE}$ dominates for heavy tracers while $D_{\rm P}$ dominates for light ones, with the two equal at $\rho$ between about 1/5 and 1/3. The law is parameterized by
\begin{equation}
\nu_0=1.41,\quad a_{\rm c}=2.15,\quad \Gamma_0=0.4,\quad c=0.10 ,
\label{eq:const}
\end{equation}
which we fit to MD in the next section. Observe that the sum above is thus the same smooth transition as was used for the viscosity but with $p=1$; if $p$ is left free it fits to 0.96 at $\Gs\ge0.4$ so we just fix it to 1. Also observe that the percolation branch vanishes entirely for $\rho>a_{\rm c}^3\approx10$, and heavier ions follow Eq.~\eqref{eq:se} alone. Lastly, when taking the tracer identical to the host for a true OCP, \textit{i.e.} $\rho=1$ and $m_2=m_1$, the percolation branch supplies between about one tenth and one fifth of the diffusion. We also expect the law to be most useful in the caged liquid, $0.1\lesssim\Gs\le1$; at weaker coupling binary collisions take over and Chapman--Enskog theory should be used.

\section{Molecular dynamics}\label{sec:md}

We simulate Yukawa plasmas with trace impurities using \textsc{LAMMPS} \cite{LAMMPS,LAMMPS1,LAMMPS2,LAMMPS3,LAMMPS4}. Methods follow from our past work \cite{Caplan2022,Caplan2023,Caplan2021}. Simulations contain 16\,384 ions, or 32\,768 for the runs with $\rho$ up to 32, of which 8 to 330 are tracers of each of four or five charges. The tracers together carry 2\% or less of the total charge in the runs with $\rho\ge4$, and no more than 6\%. Thermodynamic states are set at fixed electron density $n_e$, with $a=(3Z_1/4\pi n_e)^{1/3}$, so that $\Gamma$, $\kappa$, and $\omega_p$ are those of the pure host whatever tracers are present. Tracer masses are $m_2/m_1=\rho$ unless stated otherwise, as for nuclei of equal $Z/A$. The potential is cut off where the energy of a pair of host ions falls below $0.005\,\kB T$ and the time step is $0.025/\wdlw$ for $\kappa\le1$ and $0.04/\omega_p$ above. Each simulation is equilibrated at constant temperature and then evolved at constant energy in eight independent runs of 4000 to 8000 time units $1/\wdlw$ (2400 at $\kappa=3$).

Diffusion coefficients are calculated from the Green--Kubo integral of the velocity autocorrelation function for the tracers and from the mean squared displacement for the host, and the viscosity from the Green--Kubo integral of the shear stress autocorrelation function. 

The error in our molecular dynamics results is generally no worse than 5\%. We correct the diffusion coefficients for the hydrodynamic long time tail beyond the integration window \cite{Alder1970} and for the finite periodic box \cite{YehHummer}, using the viscosity measured in the same run. The finite size correction is the largest systematic, reaching 14\% for $\rho=32$ near melting. To check it we repeated select states with two to four times as many ions and with eight times fewer, and the corrected coefficients agree within their errors, about 1\% for the host and 3\% on average for the tracers. Longer cutoffs and a halved time step also changed nothing significant. Our errors combine the thermal noise with one quarter of the two corrections, and are typically 1--2\%, but about 5\% for $\rho\ge16$.  
The tracers do slightly skew the $\Gamma$ of the configuration and thus bias the viscosity and host diffusion coefficient weakly. For a given state the diffusion coefficient of the host differs between runs with light and with heavy tracers by about 1\% for $\Gs\le0.3$ and by up to 5\% near melting.

Our simulations span $\kappa=0.5$, 0.666, 1, and 2 at $\Gs=0.15$, 0.3, 0.5, 0.7, and 0.9, for 19 charge ratios from 1/32 to 32 at each state. Additional simulations were run including $\kappa=0.35$ and 3, $\Gs<0.1$, other mass ratios, the supercooled liquid, and the crystal. All diffusion coefficients and viscosities from these simulations are available in the supplemental materials, and identify no serious systematic weaknesses when our law is used slightly beyond the range where it was fit.

The four parameters of Eq.~\eqref{eq:const} were obtained from a least squares fit to our simulations with $\kappa<1.5$ and $0.12<\Gs<1$. The fit also includes ratios of tracer to host diffusion coefficients from earlier work; we use the white dwarf mixtures at $\kappa\approx0.35$--0.39 \cite{Caplan2022,Caplan2023}, treating the mixture as a host with the mean charge, and trace carbon in hydrogen at $\kappa=0$ from Shaffer, Baalrud \& Daligault \cite{Shaffer2017}.

\begin{figure*}[t]
\includegraphics[width=\textwidth]{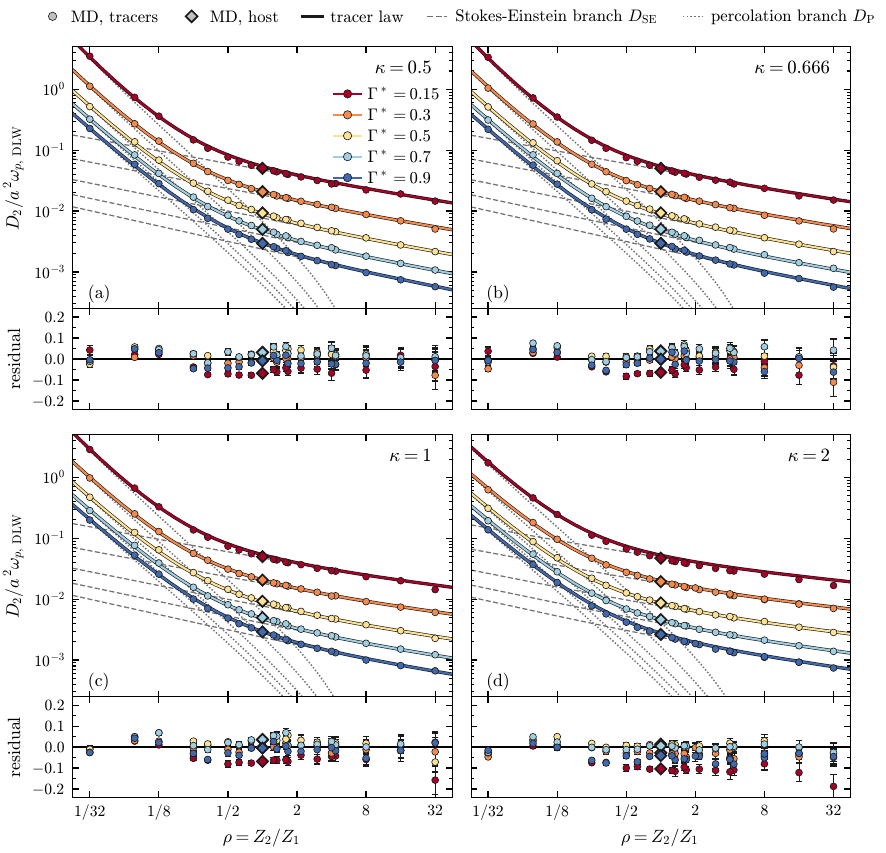}
\caption{Diffusion coefficients of tracers with charge ratios $1/32\le\rho\le32$ in our MD (circles) and from our tracer law (solid lines). The curves are qualitatively very similar across $\kappa$ and $\Gs$. Diamonds are the host ($\rho=1$). The Stokes--Einstein branch (dashed) and the percolation branch (dotted) are shown separately. Normalized residuals between the MD and the law are included.\label{fig:tracer}}
\end{figure*}

In Fig.~\ref{fig:tracer} we show our main result, the diffusion coefficients of the tracers for the 20 states of our main set of simulations compared to the law. The two branches are obvious from inspection. For $\rho\lesssim1/4$ the diffusion coefficient falls steeply with charge, roughly as $\rho^{-1.7}$, following the percolation branch over a decade in charge. For $\rho\gtrsim1$ it falls slowly, roughly as $\rho^{-1/3}$, and follows the Stokes--Einstein branch out to $\rho=32$. Between the two limits the tracers at $\rho=1/32$ diffuse about two orders of magnitude faster than those at $\rho=32$. The crossover is smooth and the host (diamonds) lies on the same curve as the tracers, just beyond the bend. The two branches intersect at nearly the same charge ratio, $1/5 \lesssim \rho \lesssim 1/3$, at every coupling and screening we simulated.

The residuals in Fig.~\ref{fig:tracer} are the fractional difference between the MD and the law, and show that the law is good to within 10\% for nearly all states, with no strong trend in charge ratio. The clearest systematic is at $\Gs=0.15$, where the law overpredicts by 5--10\% for charge ratios near one. This is the edge of the caged regime, where a sharper crossover between the branches ($p>1$) would fit better. The $\kappa=2$ simulations, which were not used in the fit, agree with the law as well as those at smaller $\kappa$ except at that coupling.
\begin{figure*}[t]
\includegraphics[width=\textwidth]{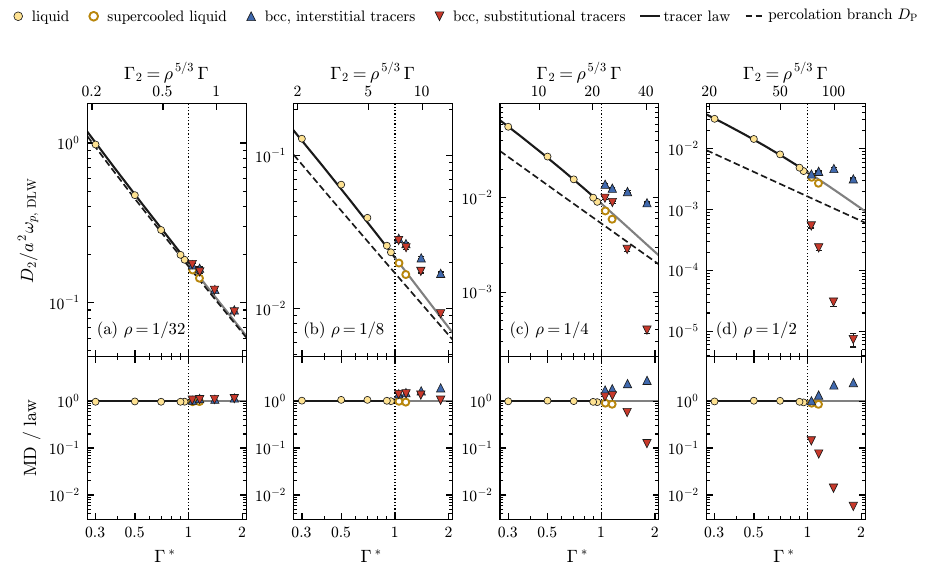}
\caption{Simulations beyond crystallization. (Top) The solid line is our tracer law of Eq.~\eqref{eq:law} and is extrapolated past melting (gray) along with the percolation branch (dashed) from Eq.~\eqref{eq:dp}. The percolation branch holds for all three structures tested beyond crystallization for our smallest $\rho$, but at larger charge only the interstitials remain mobile while the substitutional impurities freeze into the lattice. (Bottom) Ratio of the MD to the tracer law.\label{fig:crystal}}
\end{figure*}

The two corrections to the ion sphere radius in Eq.~\eqref{eq:radius} are too small to see by eye in Fig.~\ref{fig:tracer}, but they are needed for the heaviest tracers. With the radius $\rho^{1/3}$ alone the law overpredicts at $\rho=32$ by up to 25\% near melting for $\kappa\le1$, and underpredicts by about 20\% at $\kappa=2$ and intermediate coupling, no matter how the other parameters are fit.

The model is robust and is not highly sensitive to the data at any one $\kappa$, though $\nu_0$ and $a_{\rm c}$ are correlated and $\Gamma_0$ is constrained mainly by the lightest tracers. When we fit without any of the simulations with $\rho>5$ the law still predicts them to within about 5\%, and leaving out all simulations at any one $\kappa$ changes the parameters by at most a few percent. The fits to the literature data are also very good. The trace species in the white dwarf mixtures of Caplan, Bauer \& Freeman \cite{Caplan2022} (and the $^{56}$Fe added to them in Ref.~\cite{Caplan2023} at $\rho\approx3$ to 4) are reproduced to 2--3\%, while the trace carbon in hydrogen from Shaffer \cite{Shaffer2017} fits to about 10\%. The H/C mixture is especially notable because its mass ratio is twice its charge ratio, as H has $Z/A=1$ while C has $Z/A=0.5$. The percolation branch is negligible at this charge ratio, so the agreement supports the absence of a mass dependence in the Stokes--Einstein branch. At $\kappa=3$ we simulated only light tracers with $\rho\le1/2$, and they generally follow the law to better than 10\%.

The weaknesses are obvious. The model works well, to about 10\%, down to $\Gs=0.07$ but begins to fail at weaker coupling where the motion is collisional. The mass dependence in Eq.~\eqref{eq:dp} was tested at $\kappa=2$ only and with the literature H/C mixture only and is generally good to 10\%, but much lighter tracers are slower than the law near melting by up to 25\%.

As a final stress test of the model, we also consider the percolation branch when the host has crystallized. A tracer that is not caged by the liquid need not be caged by the solid. This restricts our attention to $\rho<1$, because it requires that the tracer impurity be weakly coupled so that it can percolate through the lattice as if it were a porous medium. 

To test this we simulate light tracers with $\rho=1/32$, 1/8, 1/4, and 1/2 through freezing at $\kappa=1$ in three kinds of host. The first is a liquid which is supercooled for $\Gs>1$, and could effectively be an amorphous solid. The second is a body-centered cubic (bcc) crystal of 16\,000 sites ($20^3$ unit cells) where 64 tracers of each charge replace host ions on random sites forming substitutional defects. The third is a perfect bcc crystal of 16\,000 host ions with the tracers added at random positions between the sites as interstitial defects. The crystals were simulated at $\Gs=1.05$, 1.15, 1.4, and 1.8.

In Fig.~\ref{fig:crystal} we show the diffusion coefficients of these tracers. For $\rho=1/32$ there is no break at freezing because the lightest tracer does not notice that the host has frozen. Indeed, the diffusion is almost entirely dominated by the percolation branch of the law and the Stokes--Einstein contribution is negligible (solid and dashed are effectively overlaid).  The liquid, the supercooled liquid, and both crystals lie on one line, and the percolation branch of Eq.~\eqref{eq:dp} is still good to 10--20\% out to $\Gs=1.8$. 

However, larger charge impurities find themselves trapped by the lattice. At $\rho=1/8$ the tracers remain mobile in the crystal and are up to twice as fast
as the extrapolated tracer law, perhaps because the ordered lattice offers longer open pathways that the liquid does not. However, at $\rho=1/4$ and 1/2 the two crystals separate. Interstitial tracers stay mobile with a diffusion coefficient that is generally within a factor of 2 of the extrapolated tracer law, while substitutional tracers freeze out strongly and lock in to their lattice sites. This is not the tracers crossing their own crystallization. The coupling of the tracers themselves is $\Gamma_2=\rho^{5/3}\,\Gamma$, with their ion sphere radius $\rho^{1/3}$ in place of $a$, shown on the upper axes of Fig.~\ref{fig:crystal}. It remains below $\Gamma_{\rm crit}$ in all of our simulations, and far below it where the tracers first bind. 

Fig.~\ref{fig:crystal} therefore suggests that the light species has a freezing line of its own inside the host crystal, at a host coupling that falls as $\rho$ grows. For $\rho=1/2$ the tracers are bound as soon as the host freezes, for $\rho=1/4$ the line lies near $\Gs\approx1.3$, for $\rho=1/8$ near or beyond 1.8, and for $\rho=1/32$ we find none in the range we simulated. It is plausible that this is some continuous or second order phase transition between a percolating fluid of light ions and one bound to the lattice, but our MD is insufficient to resolve it in complete detail and we leave it for future work. 

The fact that the substitutional and interstitial impurities seem to follow separate power laws at $\rho=1/4$ and $1/2$ also suggests that the tracers did not exchange between sites and interstices during our simulations, so the equilibrium diffusion coefficient in the solid probably also depends on how the tracers are shared between the two, which we have not determined.

\section{Discussion}\label{sec:discussion}

In this work we have developed a new law for the diffusion of trace ions in strongly coupled Yukawa plasmas that is accurate to about 10\% for charge ratios up to 32. Our law follows from the simple argument that an ion in a Yukawa plasma is a sphere of effective radius $Z^{1/3}$ and as such a small sphere should percolate while a large sphere should obey Stokes--Einstein. Our law is given in closed form requiring no additional integration or root finds, making it straightforward to implement in stellar evolution codes. We expect it will be most useful for screening lengths $0\lesssim\kappa\lesssim1.5$ and couplings $0.1\lesssim\Gs\le1$, though it also works well in our simulations at $\kappa=2$ and 3. The percolation branch even describes the lightest ions in the crystal, which motivates future work to resolve the phase transitions of light substitutional and interstitial defects in detail. This was only briefly resolved here and merits a detailed study of its own for its possible importance to separation physics in mixture crystallization.

Furthermore, while the law is suitable for a dilute species in a nearly pure host, real stellar and laboratory plasmas are mixtures. Future work should replace the host with a mixture and allow the tracer a finite concentration. We find some success modeling trace Fe in a C/O mixture with its average, but this is unsurprising given the small charge ratio ($8/6\approx1.33$). Likewise, the extended Coulomb logarithm $\ln(1+\Lambda)$ is a useful trick for extending to strong coupling, but more work is needed to properly join these laws to Chapman--Enskog theory at weak coupling.

\begin{acknowledgments}
This work was supported by a grant from the Simons Foundation (MP-SCMPS-00001470) to MC. Financial support for this publication comes from Cottrell Scholar Award \#CS-CSA-2023-139 sponsored by Research Corporation for Science Advancement. Large language models including Claude Opus 5 and Fable 5 were used in the preparation of this manuscript, including formatting equations and revising manuscript text, fitting models, and generating simulation scripts and plotting code.
\end{acknowledgments}



\begin{thebibliography}{41}%
\makeatletter
\providecommand \@ifxundefined [1]{%
 \@ifx{#1\undefined}
}%
\providecommand \@ifnum [1]{%
 \ifnum #1\expandafter \@firstoftwo
 \else \expandafter \@secondoftwo
 \fi
}%
\providecommand \@ifx [1]{%
 \ifx #1\expandafter \@firstoftwo
 \else \expandafter \@secondoftwo
 \fi
}%
\providecommand \natexlab [1]{#1}%
\providecommand \enquote  [1]{``#1''}%
\providecommand \bibnamefont  [1]{#1}%
\providecommand \bibfnamefont [1]{#1}%
\providecommand \citenamefont [1]{#1}%
\providecommand \href@noop [0]{\@secondoftwo}%
\providecommand \href [0]{\begingroup \@sanitize@url \@href}%
\providecommand \@href[1]{\@@startlink{#1}\@@href}%
\providecommand \@@href[1]{\endgroup#1\@@endlink}%
\providecommand \@sanitize@url [0]{\catcode `\\12\catcode `\$12\catcode `\&12\catcode `\#12\catcode `\^12\catcode `\_12\catcode `\%12\relax}%
\providecommand \@@startlink[1]{}%
\providecommand \@@endlink[0]{}%
\providecommand \url  [0]{\begingroup\@sanitize@url \@url }%
\providecommand \@url [1]{\endgroup\@href {#1}{\urlprefix }}%
\providecommand \urlprefix  [0]{URL }%
\providecommand \Eprint [0]{\href }%
\providecommand \doibase [0]{https://doi.org/}%
\providecommand \selectlanguage [0]{\@gobble}%
\providecommand \bibinfo  [0]{\@secondoftwo}%
\providecommand \bibfield  [0]{\@secondoftwo}%
\providecommand \translation [1]{[#1]}%
\providecommand \BibitemOpen [0]{}%
\providecommand \bibitemStop [0]{}%
\providecommand \bibitemNoStop [0]{.\EOS\space}%
\providecommand \EOS [0]{\spacefactor3000\relax}%
\providecommand \BibitemShut  [1]{\csname bibitem#1\endcsname}%
\let\auto@bib@innerbib\@empty
\bibitem [{\citenamefont {Chapman}\ and\ \citenamefont {Cowling}(1970)}]{ChapmanCowling}%
  \BibitemOpen
  \bibfield  {author} {\bibinfo {author} {\bibfnamefont {S.}~\bibnamefont {Chapman}}\ and\ \bibinfo {author} {\bibfnamefont {T.~G.}\ \bibnamefont {Cowling}},\ }\href@noop {} {\emph {\bibinfo {title} {The mathematical theory of non-uniform gases}}},\ \bibinfo {edition} {3rd}\ ed.\ (\bibinfo  {publisher} {Cambridge University Press},\ \bibinfo {address} {Cambridge},\ \bibinfo {year} {1970})\BibitemShut {NoStop}%
\bibitem [{\citenamefont {Paquette}\ \emph {et~al.}(1986)\citenamefont {Paquette}, \citenamefont {Pelletier}, \citenamefont {Fontaine},\ and\ \citenamefont {Michaud}}]{Paquette1986}%
  \BibitemOpen
  \bibfield  {author} {\bibinfo {author} {\bibfnamefont {C.}~\bibnamefont {Paquette}}, \bibinfo {author} {\bibfnamefont {C.}~\bibnamefont {Pelletier}}, \bibinfo {author} {\bibfnamefont {G.}~\bibnamefont {Fontaine}},\ and\ \bibinfo {author} {\bibfnamefont {G.}~\bibnamefont {Michaud}},\ }\bibfield  {title} {\bibinfo {title} {Diffusion coefficients for stellar plasmas},\ }\href@noop {} {\bibfield  {journal} {\bibinfo  {journal} {Astrophys. J. Suppl. Ser.}\ }\textbf {\bibinfo {volume} {61}},\ \bibinfo {pages} {177} (\bibinfo {year} {1986})}\BibitemShut {NoStop}%
\bibitem [{\citenamefont {Hansen}\ \emph {et~al.}(1975)\citenamefont {Hansen}, \citenamefont {McDonald},\ and\ \citenamefont {Pollock}}]{Hansen1975}%
  \BibitemOpen
  \bibfield  {author} {\bibinfo {author} {\bibfnamefont {J.~P.}\ \bibnamefont {Hansen}}, \bibinfo {author} {\bibfnamefont {I.~R.}\ \bibnamefont {McDonald}},\ and\ \bibinfo {author} {\bibfnamefont {E.~L.}\ \bibnamefont {Pollock}},\ }\bibfield  {title} {\bibinfo {title} {Statistical mechanics of dense ionized matter. {III}. {D}ynamical properties of the classical one-component plasma},\ }\href@noop {} {\bibfield  {journal} {\bibinfo  {journal} {Phys. Rev. A}\ }\textbf {\bibinfo {volume} {11}},\ \bibinfo {pages} {1025} (\bibinfo {year} {1975})}\BibitemShut {NoStop}%
\bibitem [{\citenamefont {Ohta}\ and\ \citenamefont {Hamaguchi}(2000)}]{Ohta2000}%
  \BibitemOpen
  \bibfield  {author} {\bibinfo {author} {\bibfnamefont {H.}~\bibnamefont {Ohta}}\ and\ \bibinfo {author} {\bibfnamefont {S.}~\bibnamefont {Hamaguchi}},\ }\bibfield  {title} {\bibinfo {title} {Molecular dynamics evaluation of self-diffusion in {Y}ukawa systems},\ }\href@noop {} {\bibfield  {journal} {\bibinfo  {journal} {Phys. Plasmas}\ }\textbf {\bibinfo {volume} {7}},\ \bibinfo {pages} {4506} (\bibinfo {year} {2000})}\BibitemShut {NoStop}%
\bibitem [{\citenamefont {Daligault}(2006)}]{Daligault2006}%
  \BibitemOpen
  \bibfield  {author} {\bibinfo {author} {\bibfnamefont {J.}~\bibnamefont {Daligault}},\ }\bibfield  {title} {\bibinfo {title} {Liquid-state properties of a one-component plasma},\ }\href@noop {} {\bibfield  {journal} {\bibinfo  {journal} {Phys. Rev. Lett.}\ }\textbf {\bibinfo {volume} {96}},\ \bibinfo {pages} {065003} (\bibinfo {year} {2006})}\BibitemShut {NoStop}%
\bibitem [{\citenamefont {Daligault}(2012{\natexlab{a}})}]{Daligault2012PRL}%
  \BibitemOpen
  \bibfield  {author} {\bibinfo {author} {\bibfnamefont {J.}~\bibnamefont {Daligault}},\ }\bibfield  {title} {\bibinfo {title} {Diffusion in ionic mixtures across coupling regimes},\ }\href@noop {} {\bibfield  {journal} {\bibinfo  {journal} {Phys. Rev. Lett.}\ }\textbf {\bibinfo {volume} {108}},\ \bibinfo {pages} {225004} (\bibinfo {year} {2012}{\natexlab{a}})}\BibitemShut {NoStop}%
\bibitem [{\citenamefont {Daligault}(2012{\natexlab{b}})}]{Daligault2012PRE}%
  \BibitemOpen
  \bibfield  {author} {\bibinfo {author} {\bibfnamefont {J.}~\bibnamefont {Daligault}},\ }\bibfield  {title} {\bibinfo {title} {Practical model for the self-diffusion coefficient in {Y}ukawa one-component plasmas},\ }\href@noop {} {\bibfield  {journal} {\bibinfo  {journal} {Phys. Rev. E}\ }\textbf {\bibinfo {volume} {86}},\ \bibinfo {pages} {047401} (\bibinfo {year} {2012}{\natexlab{b}})}\BibitemShut {NoStop}%
\bibitem [{\citenamefont {Baalrud}\ and\ \citenamefont {Daligault}(2013)}]{Baalrud2013}%
  \BibitemOpen
  \bibfield  {author} {\bibinfo {author} {\bibfnamefont {S.~D.}\ \bibnamefont {Baalrud}}\ and\ \bibinfo {author} {\bibfnamefont {J.}~\bibnamefont {Daligault}},\ }\bibfield  {title} {\bibinfo {title} {Effective potential theory for transport coefficients across coupling regimes},\ }\href@noop {} {\bibfield  {journal} {\bibinfo  {journal} {Phys. Rev. Lett.}\ }\textbf {\bibinfo {volume} {110}},\ \bibinfo {pages} {235001} (\bibinfo {year} {2013})}\BibitemShut {NoStop}%
\bibitem [{\citenamefont {Stanton}\ and\ \citenamefont {Murillo}(2016)}]{Stanton2016}%
  \BibitemOpen
  \bibfield  {author} {\bibinfo {author} {\bibfnamefont {L.~G.}\ \bibnamefont {Stanton}}\ and\ \bibinfo {author} {\bibfnamefont {M.~S.}\ \bibnamefont {Murillo}},\ }\bibfield  {title} {\bibinfo {title} {Ionic transport in high-energy-density matter},\ }\href@noop {} {\bibfield  {journal} {\bibinfo  {journal} {Phys. Rev. E}\ }\textbf {\bibinfo {volume} {93}},\ \bibinfo {pages} {043203} (\bibinfo {year} {2016})}\BibitemShut {NoStop}%
\bibitem [{\citenamefont {Saigo}\ and\ \citenamefont {Hamaguchi}(2002)}]{Saigo2002}%
  \BibitemOpen
  \bibfield  {author} {\bibinfo {author} {\bibfnamefont {T.}~\bibnamefont {Saigo}}\ and\ \bibinfo {author} {\bibfnamefont {S.}~\bibnamefont {Hamaguchi}},\ }\bibfield  {title} {\bibinfo {title} {Shear viscosity of strongly coupled {Y}ukawa systems},\ }\href@noop {} {\bibfield  {journal} {\bibinfo  {journal} {Phys. Plasmas}\ }\textbf {\bibinfo {volume} {9}},\ \bibinfo {pages} {1210} (\bibinfo {year} {2002})}\BibitemShut {NoStop}%
\bibitem [{\citenamefont {Donk{\'o}}\ and\ \citenamefont {Hartmann}(2008)}]{Donko2008}%
  \BibitemOpen
  \bibfield  {author} {\bibinfo {author} {\bibfnamefont {Z.}~\bibnamefont {Donk{\'o}}}\ and\ \bibinfo {author} {\bibfnamefont {P.}~\bibnamefont {Hartmann}},\ }\bibfield  {title} {\bibinfo {title} {Shear viscosity of strongly coupled {Y}ukawa liquids},\ }\href@noop {} {\bibfield  {journal} {\bibinfo  {journal} {Phys. Rev. E}\ }\textbf {\bibinfo {volume} {78}},\ \bibinfo {pages} {026408} (\bibinfo {year} {2008})}\BibitemShut {NoStop}%
\bibitem [{\citenamefont {Daligault}\ \emph {et~al.}(2014)\citenamefont {Daligault}, \citenamefont {Rasmussen},\ and\ \citenamefont {Baalrud}}]{Daligault2014}%
  \BibitemOpen
  \bibfield  {author} {\bibinfo {author} {\bibfnamefont {J.}~\bibnamefont {Daligault}}, \bibinfo {author} {\bibfnamefont {K.~{\O}.}\ \bibnamefont {Rasmussen}},\ and\ \bibinfo {author} {\bibfnamefont {S.~D.}\ \bibnamefont {Baalrud}},\ }\bibfield  {title} {\bibinfo {title} {Determination of the shear viscosity of the one-component plasma},\ }\href@noop {} {\bibfield  {journal} {\bibinfo  {journal} {Phys. Rev. E}\ }\textbf {\bibinfo {volume} {90}},\ \bibinfo {pages} {033105} (\bibinfo {year} {2014})}\BibitemShut {NoStop}%
\bibitem [{\citenamefont {Caplan}\ \emph {et~al.}(2022)\citenamefont {Caplan}, \citenamefont {Bauer},\ and\ \citenamefont {Freeman}}]{Caplan2022}%
  \BibitemOpen
  \bibfield  {author} {\bibinfo {author} {\bibfnamefont {M.~E.}\ \bibnamefont {Caplan}}, \bibinfo {author} {\bibfnamefont {E.~B.}\ \bibnamefont {Bauer}},\ and\ \bibinfo {author} {\bibfnamefont {I.~F.}\ \bibnamefont {Freeman}},\ }\bibfield  {title} {\bibinfo {title} {Accurate diffusion coefficients for dense white dwarf plasma mixtures},\ }\href@noop {} {\bibfield  {journal} {\bibinfo  {journal} {Mon. Not. R. Astron. Soc. Lett.}\ }\textbf {\bibinfo {volume} {513}},\ \bibinfo {pages} {L52} (\bibinfo {year} {2022})}\BibitemShut {NoStop}%
\bibitem [{\citenamefont {Caplan}(2023)}]{Caplan2023}%
  \BibitemOpen
  \bibfield  {author} {\bibinfo {author} {\bibfnamefont {M.~E.}\ \bibnamefont {Caplan}},\ }\bibfield  {title} {\bibinfo {title} {Diffusion coefficients of $^{56}${F}e in {C}-{O} and {O}-{N}e white dwarfs},\ }\href@noop {} {\bibfield  {journal} {\bibinfo  {journal} {Res. Notes AAS}\ }\textbf {\bibinfo {volume} {7}} (\bibinfo {year} {2023})},\ \Eprint {https://arxiv.org/abs/2304.07228} {arXiv:2304.07228} \BibitemShut {NoStop}%
\bibitem [{\citenamefont {Caplan}\ \emph {et~al.}()\citenamefont {Caplan}, \citenamefont {Bauer},\ and\ \citenamefont {Smith}}]{CaplanLetter}%
  \BibitemOpen
  \bibfield  {author} {\bibinfo {author} {\bibfnamefont {M.~E.}\ \bibnamefont {Caplan}}, \bibinfo {author} {\bibfnamefont {E.~B.}\ \bibnamefont {Bauer}},\ and\ \bibinfo {author} {\bibfnamefont {N.~T.}\ \bibnamefont {Smith}},\ }\bibfield  {title} {\bibinfo {title} {Generalized model for diffusion in arbitrary {Y}ukawa plasma mixtures from weak to strong coupling},\ }\bibinfo {note} {in preparation}\BibitemShut {NoStop}%
\bibitem [{\citenamefont {Hansen}\ \emph {et~al.}(1985)\citenamefont {Hansen}, \citenamefont {Joly},\ and\ \citenamefont {McDonald}}]{Hansen1985}%
  \BibitemOpen
  \bibfield  {author} {\bibinfo {author} {\bibfnamefont {J.~P.}\ \bibnamefont {Hansen}}, \bibinfo {author} {\bibfnamefont {F.}~\bibnamefont {Joly}},\ and\ \bibinfo {author} {\bibfnamefont {I.~R.}\ \bibnamefont {McDonald}},\ }\bibfield  {title} {\bibinfo {title} {Self-diffusion, interdiffusion and long wavelength plasma oscillations in binary ionic mixtures},\ }\href@noop {} {\bibfield  {journal} {\bibinfo  {journal} {Physica A}\ }\textbf {\bibinfo {volume} {132}},\ \bibinfo {pages} {472} (\bibinfo {year} {1985})}\BibitemShut {NoStop}%
\bibitem [{\citenamefont {Haxhimali}\ \emph {et~al.}(2014)\citenamefont {Haxhimali}, \citenamefont {Rudd}, \citenamefont {Cabot},\ and\ \citenamefont {Graziani}}]{Haxhimali2014}%
  \BibitemOpen
  \bibfield  {author} {\bibinfo {author} {\bibfnamefont {T.}~\bibnamefont {Haxhimali}}, \bibinfo {author} {\bibfnamefont {R.~E.}\ \bibnamefont {Rudd}}, \bibinfo {author} {\bibfnamefont {W.~H.}\ \bibnamefont {Cabot}},\ and\ \bibinfo {author} {\bibfnamefont {F.~R.}\ \bibnamefont {Graziani}},\ }\bibfield  {title} {\bibinfo {title} {Diffusivity in asymmetric {Y}ukawa ionic mixtures in dense plasmas},\ }\href@noop {} {\bibfield  {journal} {\bibinfo  {journal} {Phys. Rev. E}\ }\textbf {\bibinfo {volume} {90}},\ \bibinfo {pages} {023104} (\bibinfo {year} {2014})}\BibitemShut {NoStop}%
\bibitem [{\citenamefont {Ticknor}\ \emph {et~al.}(2016)\citenamefont {Ticknor}, \citenamefont {Kress}, \citenamefont {Collins}, \citenamefont {Cl{\'e}rouin}, \citenamefont {Arnault},\ and\ \citenamefont {Decoster}}]{Ticknor2016}%
  \BibitemOpen
  \bibfield  {author} {\bibinfo {author} {\bibfnamefont {C.}~\bibnamefont {Ticknor}}, \bibinfo {author} {\bibfnamefont {J.~D.}\ \bibnamefont {Kress}}, \bibinfo {author} {\bibfnamefont {L.~A.}\ \bibnamefont {Collins}}, \bibinfo {author} {\bibfnamefont {J.}~\bibnamefont {Cl{\'e}rouin}}, \bibinfo {author} {\bibfnamefont {P.}~\bibnamefont {Arnault}},\ and\ \bibinfo {author} {\bibfnamefont {A.}~\bibnamefont {Decoster}},\ }\bibfield  {title} {\bibinfo {title} {Transport properties of an asymmetric mixture in the dense plasma regime},\ }\href@noop {} {\bibfield  {journal} {\bibinfo  {journal} {Phys. Rev. E}\ }\textbf {\bibinfo {volume} {93}},\ \bibinfo {pages} {063208} (\bibinfo {year} {2016})}\BibitemShut {NoStop}%
\bibitem [{\citenamefont {Shaffer}\ \emph {et~al.}(2017)\citenamefont {Shaffer}, \citenamefont {Baalrud},\ and\ \citenamefont {Daligault}}]{Shaffer2017}%
  \BibitemOpen
  \bibfield  {author} {\bibinfo {author} {\bibfnamefont {N.~R.}\ \bibnamefont {Shaffer}}, \bibinfo {author} {\bibfnamefont {S.~D.}\ \bibnamefont {Baalrud}},\ and\ \bibinfo {author} {\bibfnamefont {J.}~\bibnamefont {Daligault}},\ }\bibfield  {title} {\bibinfo {title} {Effective potential theory for diffusion in binary ionic mixtures},\ }\href@noop {} {\bibfield  {journal} {\bibinfo  {journal} {Phys. Rev. E}\ }\textbf {\bibinfo {volume} {95}},\ \bibinfo {pages} {013206} (\bibinfo {year} {2017})}\BibitemShut {NoStop}%
\bibitem [{\citenamefont {Hughto}\ \emph {et~al.}(2010)\citenamefont {Hughto}, \citenamefont {Schneider}, \citenamefont {Horowitz},\ and\ \citenamefont {Berry}}]{Hughto2010}%
  \BibitemOpen
  \bibfield  {author} {\bibinfo {author} {\bibfnamefont {J.}~\bibnamefont {Hughto}}, \bibinfo {author} {\bibfnamefont {A.~S.}\ \bibnamefont {Schneider}}, \bibinfo {author} {\bibfnamefont {C.~J.}\ \bibnamefont {Horowitz}},\ and\ \bibinfo {author} {\bibfnamefont {D.~K.}\ \bibnamefont {Berry}},\ }\bibfield  {title} {\bibinfo {title} {Diffusion of neon in white dwarf stars},\ }\href@noop {} {\bibfield  {journal} {\bibinfo  {journal} {Phys. Rev. E}\ }\textbf {\bibinfo {volume} {82}},\ \bibinfo {pages} {066401} (\bibinfo {year} {2010})}\BibitemShut {NoStop}%
\bibitem [{\citenamefont {White}\ \emph {et~al.}(2019)\citenamefont {White}, \citenamefont {Ticknor}, \citenamefont {Meyer}, \citenamefont {Kress},\ and\ \citenamefont {Collins}}]{White2019}%
  \BibitemOpen
  \bibfield  {author} {\bibinfo {author} {\bibfnamefont {A.~J.}\ \bibnamefont {White}}, \bibinfo {author} {\bibfnamefont {C.}~\bibnamefont {Ticknor}}, \bibinfo {author} {\bibfnamefont {E.~R.}\ \bibnamefont {Meyer}}, \bibinfo {author} {\bibfnamefont {J.~D.}\ \bibnamefont {Kress}},\ and\ \bibinfo {author} {\bibfnamefont {L.~A.}\ \bibnamefont {Collins}},\ }\bibfield  {title} {\bibinfo {title} {Multicomponent mutual diffusion in the warm, dense matter regime},\ }\href@noop {} {\bibfield  {journal} {\bibinfo  {journal} {Phys. Rev. E}\ }\textbf {\bibinfo {volume} {100}},\ \bibinfo {pages} {033213} (\bibinfo {year} {2019})}\BibitemShut {NoStop}%
\bibitem [{\citenamefont {Bildsten}\ and\ \citenamefont {Hall}(2001)}]{Bildsten2001}%
  \BibitemOpen
  \bibfield  {author} {\bibinfo {author} {\bibfnamefont {L.}~\bibnamefont {Bildsten}}\ and\ \bibinfo {author} {\bibfnamefont {D.~M.}\ \bibnamefont {Hall}},\ }\bibfield  {title} {\bibinfo {title} {Gravitational settling of $^{22}${N}e in liquid white dwarf interiors},\ }\href@noop {} {\bibfield  {journal} {\bibinfo  {journal} {Astrophys. J.}\ }\textbf {\bibinfo {volume} {549}},\ \bibinfo {pages} {L219} (\bibinfo {year} {2001})}\BibitemShut {NoStop}%
\bibitem [{\citenamefont {Bauer}\ \emph {et~al.}(2020)\citenamefont {Bauer}, \citenamefont {Schwab}, \citenamefont {Bildsten},\ and\ \citenamefont {Cheng}}]{Bauer2020}%
  \BibitemOpen
  \bibfield  {author} {\bibinfo {author} {\bibfnamefont {E.~B.}\ \bibnamefont {Bauer}}, \bibinfo {author} {\bibfnamefont {J.}~\bibnamefont {Schwab}}, \bibinfo {author} {\bibfnamefont {L.}~\bibnamefont {Bildsten}},\ and\ \bibinfo {author} {\bibfnamefont {S.}~\bibnamefont {Cheng}},\ }\bibfield  {title} {\bibinfo {title} {Multi-gigayear white dwarf cooling delays from clustering-enhanced gravitational sedimentation},\ }\href@noop {} {\bibfield  {journal} {\bibinfo  {journal} {Astrophys. J.}\ }\textbf {\bibinfo {volume} {902}},\ \bibinfo {pages} {93} (\bibinfo {year} {2020})}\BibitemShut {NoStop}%
\bibitem [{\citenamefont {Caplan}\ \emph {et~al.}(2021)\citenamefont {Caplan}, \citenamefont {Freeman}, \citenamefont {Horowitz}, \citenamefont {Cumming},\ and\ \citenamefont {Bellinger}}]{Caplan2021}%
  \BibitemOpen
  \bibfield  {author} {\bibinfo {author} {\bibfnamefont {M.~E.}\ \bibnamefont {Caplan}}, \bibinfo {author} {\bibfnamefont {I.~F.}\ \bibnamefont {Freeman}}, \bibinfo {author} {\bibfnamefont {C.~J.}\ \bibnamefont {Horowitz}}, \bibinfo {author} {\bibfnamefont {A.}~\bibnamefont {Cumming}},\ and\ \bibinfo {author} {\bibfnamefont {E.~P.}\ \bibnamefont {Bellinger}},\ }\bibfield  {title} {\bibinfo {title} {Cooling delays from iron sedimentation and iron inner cores in white dwarfs},\ }\href@noop {} {\bibfield  {journal} {\bibinfo  {journal} {Astrophys. J. Lett.}\ }\textbf {\bibinfo {volume} {919}},\ \bibinfo {pages} {L12} (\bibinfo {year} {2021})}\BibitemShut {NoStop}%
\bibitem [{\citenamefont {Blouin}\ \emph {et~al.}(2021)\citenamefont {Blouin}, \citenamefont {Daligault},\ and\ \citenamefont {Saumon}}]{Blouin2021}%
  \BibitemOpen
  \bibfield  {author} {\bibinfo {author} {\bibfnamefont {S.}~\bibnamefont {Blouin}}, \bibinfo {author} {\bibfnamefont {J.}~\bibnamefont {Daligault}},\ and\ \bibinfo {author} {\bibfnamefont {D.}~\bibnamefont {Saumon}},\ }\bibfield  {title} {\bibinfo {title} {$^{22}${N}e phase separation as a solution to the ultramassive white dwarf cooling anomaly},\ }\href@noop {} {\bibfield  {journal} {\bibinfo  {journal} {Astrophys. J. Lett.}\ }\textbf {\bibinfo {volume} {911}},\ \bibinfo {pages} {L5} (\bibinfo {year} {2021})}\BibitemShut {NoStop}%
\bibitem [{\citenamefont {Jermyn}\ \emph {et~al.}(2023)\citenamefont {Jermyn}, \citenamefont {Bauer}, \citenamefont {Schwab}, \citenamefont {Farmer}, \citenamefont {Ball}, \citenamefont {Bellinger} \emph {et~al.}}]{Jermyn2023}%
  \BibitemOpen
  \bibfield  {author} {\bibinfo {author} {\bibfnamefont {A.~S.}\ \bibnamefont {Jermyn}}, \bibinfo {author} {\bibfnamefont {E.~B.}\ \bibnamefont {Bauer}}, \bibinfo {author} {\bibfnamefont {J.}~\bibnamefont {Schwab}}, \bibinfo {author} {\bibfnamefont {R.}~\bibnamefont {Farmer}}, \bibinfo {author} {\bibfnamefont {W.~H.}\ \bibnamefont {Ball}}, \bibinfo {author} {\bibfnamefont {E.~P.}\ \bibnamefont {Bellinger}}, \emph {et~al.},\ }\bibfield  {title} {\bibinfo {title} {Modules for {E}xperiments in {S}tellar {A}strophysics ({MESA}): time-dependent convection, energy conservation, automatic differentiation, and infrastructure},\ }\href@noop {} {\bibfield  {journal} {\bibinfo  {journal} {Astrophys. J. Suppl. Ser.}\ }\textbf {\bibinfo {volume} {265}},\ \bibinfo {pages} {15} (\bibinfo {year} {2023})}\BibitemShut {NoStop}%
\bibitem [{\citenamefont {Kirkpatrick}(1973)}]{Kirkpatrick1973}%
  \BibitemOpen
  \bibfield  {author} {\bibinfo {author} {\bibfnamefont {S.}~\bibnamefont {Kirkpatrick}},\ }\bibfield  {title} {\bibinfo {title} {Percolation and conduction},\ }\href@noop {} {\bibfield  {journal} {\bibinfo  {journal} {Rev. Mod. Phys.}\ }\textbf {\bibinfo {volume} {45}},\ \bibinfo {pages} {574} (\bibinfo {year} {1973})}\BibitemShut {NoStop}%
\bibitem [{\citenamefont {Stauffer}\ and\ \citenamefont {Aharony}(1994)}]{Stauffer1994}%
  \BibitemOpen
  \bibfield  {author} {\bibinfo {author} {\bibfnamefont {D.}~\bibnamefont {Stauffer}}\ and\ \bibinfo {author} {\bibfnamefont {A.}~\bibnamefont {Aharony}},\ }\href@noop {} {\emph {\bibinfo {title} {Introduction to percolation theory}}},\ \bibinfo {edition} {2nd}\ ed.\ (\bibinfo  {publisher} {Taylor \& Francis},\ \bibinfo {address} {London},\ \bibinfo {year} {1994})\BibitemShut {NoStop}%
\bibitem [{\citenamefont {Vaulina}\ and\ \citenamefont {Khrapak}(2000)}]{Vaulina2000}%
  \BibitemOpen
  \bibfield  {author} {\bibinfo {author} {\bibfnamefont {O.~S.}\ \bibnamefont {Vaulina}}\ and\ \bibinfo {author} {\bibfnamefont {S.~A.}\ \bibnamefont {Khrapak}},\ }\bibfield  {title} {\bibinfo {title} {Scaling law for the fluid-solid phase transition in {Y}ukawa systems (dusty plasmas)},\ }\href@noop {} {\bibfield  {journal} {\bibinfo  {journal} {J. Exp. Theor. Phys.}\ }\textbf {\bibinfo {volume} {90}},\ \bibinfo {pages} {287} (\bibinfo {year} {2000})}\BibitemShut {NoStop}%
\bibitem [{\citenamefont {Vaulina}\ \emph {et~al.}(2002)\citenamefont {Vaulina}, \citenamefont {Khrapak},\ and\ \citenamefont {Morfill}}]{Vaulina2002}%
  \BibitemOpen
  \bibfield  {author} {\bibinfo {author} {\bibfnamefont {O.}~\bibnamefont {Vaulina}}, \bibinfo {author} {\bibfnamefont {S.}~\bibnamefont {Khrapak}},\ and\ \bibinfo {author} {\bibfnamefont {G.}~\bibnamefont {Morfill}},\ }\bibfield  {title} {\bibinfo {title} {Universal scaling in complex (dusty) plasmas},\ }\href@noop {} {\bibfield  {journal} {\bibinfo  {journal} {Phys. Rev. E}\ }\textbf {\bibinfo {volume} {66}},\ \bibinfo {pages} {016404} (\bibinfo {year} {2002})}\BibitemShut {NoStop}%
\bibitem [{\citenamefont {Melands\o}(1996)}]{Melandso1996}%
  \BibitemOpen
  \bibfield  {author} {\bibinfo {author} {\bibfnamefont {F.}~\bibnamefont {Melands\o}},\ }\bibfield  {title} {\bibinfo {title} {Lattice waves in dust plasma crystals},\ }\href@noop {} {\bibfield  {journal} {\bibinfo  {journal} {Physics of Plasmas}\ }\textbf {\bibinfo {volume} {3}},\ \bibinfo {pages} {3890} (\bibinfo {year} {1996})}\BibitemShut {NoStop}%
\bibitem [{\citenamefont {{Baiko}}\ and\ \citenamefont {{Chugunov}}(2022)}]{Baiko2022}%
  \BibitemOpen
  \bibfield  {author} {\bibinfo {author} {\bibfnamefont {D.~A.}\ \bibnamefont {{Baiko}}}\ and\ \bibinfo {author} {\bibfnamefont {A.~I.}\ \bibnamefont {{Chugunov}}},\ }\bibfield  {title} {\bibinfo {title} {{Ab initio thermodynamics of one-component plasma for astrophysics of white dwarfs and neutron stars}},\ }\href {https://doi.org/10.1093/mnras/stab3613} {\bibfield  {journal} {\bibinfo  {journal} {Mon. Not. R. Astron. Soc.}\ }\textbf {\bibinfo {volume} {510}},\ \bibinfo {pages} {2628} (\bibinfo {year} {2022})},\ \Eprint {https://arxiv.org/abs/2112.04822} {arXiv:2112.04822 [astro-ph.HE]} \BibitemShut {NoStop}%
\bibitem [{\citenamefont {Hamaguchi}\ \emph {et~al.}(1997)\citenamefont {Hamaguchi}, \citenamefont {Farouki},\ and\ \citenamefont {Dubin}}]{Hamaguchi1997}%
  \BibitemOpen
  \bibfield  {author} {\bibinfo {author} {\bibfnamefont {S.}~\bibnamefont {Hamaguchi}}, \bibinfo {author} {\bibfnamefont {R.~T.}\ \bibnamefont {Farouki}},\ and\ \bibinfo {author} {\bibfnamefont {D.~H.~E.}\ \bibnamefont {Dubin}},\ }\bibfield  {title} {\bibinfo {title} {Triple point of {Y}ukawa systems},\ }\href@noop {} {\bibfield  {journal} {\bibinfo  {journal} {Phys. Rev. E}\ }\textbf {\bibinfo {volume} {56}},\ \bibinfo {pages} {4671} (\bibinfo {year} {1997})}\BibitemShut {NoStop}%
\bibitem [{\citenamefont {Eyring}(1936)}]{Eyring1936}%
  \BibitemOpen
  \bibfield  {author} {\bibinfo {author} {\bibfnamefont {H.}~\bibnamefont {Eyring}},\ }\bibfield  {title} {\bibinfo {title} {Viscosity, plasticity, and diffusion as examples of absolute reaction rates},\ }\href@noop {} {\bibfield  {journal} {\bibinfo  {journal} {J. Chem. Phys.}\ }\textbf {\bibinfo {volume} {4}},\ \bibinfo {pages} {283} (\bibinfo {year} {1936})}\BibitemShut {NoStop}%
\bibitem [{\citenamefont {Thompson}\ \emph {et~al.}(2022)\citenamefont {Thompson}, \citenamefont {Aktulga}, \citenamefont {Berger}, \citenamefont {Bolintineanu}, \citenamefont {Brown}, \citenamefont {Crozier} \emph {et~al.}}]{LAMMPS}%
  \BibitemOpen
  \bibfield  {author} {\bibinfo {author} {\bibfnamefont {A.~P.}\ \bibnamefont {Thompson}}, \bibinfo {author} {\bibfnamefont {H.~M.}\ \bibnamefont {Aktulga}}, \bibinfo {author} {\bibfnamefont {R.}~\bibnamefont {Berger}}, \bibinfo {author} {\bibfnamefont {D.~S.}\ \bibnamefont {Bolintineanu}}, \bibinfo {author} {\bibfnamefont {W.~M.}\ \bibnamefont {Brown}}, \bibinfo {author} {\bibfnamefont {P.~S.}\ \bibnamefont {Crozier}}, \emph {et~al.},\ }\bibfield  {title} {\bibinfo {title} {{LAMMPS} -- a flexible simulation tool for particle-based materials modeling at the atomic, meso, and continuum scales},\ }\href@noop {} {\bibfield  {journal} {\bibinfo  {journal} {Comput. Phys. Commun.}\ }\textbf {\bibinfo {volume} {271}},\ \bibinfo {pages} {108171} (\bibinfo {year} {2022})}\BibitemShut {NoStop}%
\bibitem [{\citenamefont {Brown}\ \emph {et~al.}(2011)\citenamefont {Brown}, \citenamefont {Wang}, \citenamefont {Plimpton},\ and\ \citenamefont {Tharrington}}]{LAMMPS1}%
  \BibitemOpen
  \bibfield  {author} {\bibinfo {author} {\bibfnamefont {W.~M.}\ \bibnamefont {Brown}}, \bibinfo {author} {\bibfnamefont {P.}~\bibnamefont {Wang}}, \bibinfo {author} {\bibfnamefont {S.~J.}\ \bibnamefont {Plimpton}},\ and\ \bibinfo {author} {\bibfnamefont {A.~N.}\ \bibnamefont {Tharrington}},\ }\bibfield  {title} {\bibinfo {title} {Implementing molecular dynamics on hybrid high performance computers--short range forces},\ }\href@noop {} {\bibfield  {journal} {\bibinfo  {journal} {Computer Physics Communications}\ }\textbf {\bibinfo {volume} {182}},\ \bibinfo {pages} {898} (\bibinfo {year} {2011})}\BibitemShut {NoStop}%
\bibitem [{\citenamefont {Brown}\ \emph {et~al.}(2012)\citenamefont {Brown}, \citenamefont {Kohlmeyer}, \citenamefont {Plimpton},\ and\ \citenamefont {Tharrington}}]{LAMMPS2}%
  \BibitemOpen
  \bibfield  {author} {\bibinfo {author} {\bibfnamefont {W.~M.}\ \bibnamefont {Brown}}, \bibinfo {author} {\bibfnamefont {A.}~\bibnamefont {Kohlmeyer}}, \bibinfo {author} {\bibfnamefont {S.~J.}\ \bibnamefont {Plimpton}},\ and\ \bibinfo {author} {\bibfnamefont {A.~N.}\ \bibnamefont {Tharrington}},\ }\bibfield  {title} {\bibinfo {title} {Implementing molecular dynamics on hybrid high performance computers--particle--particle particle-mesh},\ }\href@noop {} {\bibfield  {journal} {\bibinfo  {journal} {Computer Physics Communications}\ }\textbf {\bibinfo {volume} {183}},\ \bibinfo {pages} {449} (\bibinfo {year} {2012})}\BibitemShut {NoStop}%
\bibitem [{\citenamefont {Nguyen}\ and\ \citenamefont {Plimpton}(2015)}]{LAMMPS3}%
  \BibitemOpen
  \bibfield  {author} {\bibinfo {author} {\bibfnamefont {T.~D.}\ \bibnamefont {Nguyen}}\ and\ \bibinfo {author} {\bibfnamefont {S.~J.}\ \bibnamefont {Plimpton}},\ }\bibfield  {title} {\bibinfo {title} {Accelerating dissipative particle dynamics simulations for soft matter systems},\ }\href@noop {} {\bibfield  {journal} {\bibinfo  {journal} {Computational Materials Science}\ }\textbf {\bibinfo {volume} {100}},\ \bibinfo {pages} {173} (\bibinfo {year} {2015})}\BibitemShut {NoStop}%
\bibitem [{\citenamefont {Nguyen}(2017)}]{LAMMPS4}%
  \BibitemOpen
  \bibfield  {author} {\bibinfo {author} {\bibfnamefont {T.~D.}\ \bibnamefont {Nguyen}},\ }\bibfield  {title} {\bibinfo {title} {Gpu-accelerated tersoff potentials for massively parallel molecular dynamics simulations},\ }\href@noop {} {\bibfield  {journal} {\bibinfo  {journal} {Computer Physics Communications}\ }\textbf {\bibinfo {volume} {212}},\ \bibinfo {pages} {113} (\bibinfo {year} {2017})}\BibitemShut {NoStop}%
\bibitem [{\citenamefont {Alder}\ and\ \citenamefont {Wainwright}(1970)}]{Alder1970}%
  \BibitemOpen
  \bibfield  {author} {\bibinfo {author} {\bibfnamefont {B.~J.}\ \bibnamefont {Alder}}\ and\ \bibinfo {author} {\bibfnamefont {T.~E.}\ \bibnamefont {Wainwright}},\ }\bibfield  {title} {\bibinfo {title} {Decay of the velocity autocorrelation function},\ }\href@noop {} {\bibfield  {journal} {\bibinfo  {journal} {Phys. Rev. A}\ }\textbf {\bibinfo {volume} {1}},\ \bibinfo {pages} {18} (\bibinfo {year} {1970})}\BibitemShut {NoStop}%
\bibitem [{\citenamefont {Yeh}\ and\ \citenamefont {Hummer}(2004)}]{YehHummer}%
  \BibitemOpen
  \bibfield  {author} {\bibinfo {author} {\bibfnamefont {I.-C.}\ \bibnamefont {Yeh}}\ and\ \bibinfo {author} {\bibfnamefont {G.}~\bibnamefont {Hummer}},\ }\bibfield  {title} {\bibinfo {title} {System-size dependence of diffusion coefficients and viscosities from molecular dynamics simulations with periodic boundary conditions},\ }\href@noop {} {\bibfield  {journal} {\bibinfo  {journal} {J. Phys. Chem. B}\ }\textbf {\bibinfo {volume} {108}},\ \bibinfo {pages} {15873} (\bibinfo {year} {2004})}\BibitemShut {NoStop}%
\end{thebibliography}

%

\end{document}